\documentclass[11pt,a4paper]{article}

\usepackage[a4paper,margin=2.5cm]{geometry}
\usepackage{graphicx} 
\usepackage{datetime} 
    \ddmmyyyydate

\usepackage{amsmath}
\usepackage{enumitem,paralist}
\usepackage{setspace}
\usepackage{array}
\usepackage{siunitx}
\usepackage{bibunits}
\usepackage{hyperref}

\newcounter{suppnote}
\renewcommand{\thesuppnote}{\arabic{suppnote}}

\newcommand{\suppnotesection}[2]{%
    \refstepcounter{suppnote}%
    \subsection*{Supplementary Note~\thesuppnote: #1}%
    \label{#2}}

\usepackage{xcolor}
\usepackage{tcolorbox}
\usepackage{tocloft}
\usepackage{titlesec}

\setlist{
  topsep=0.3em,
  itemsep=0.2em,
  parsep=0pt,
  partopsep=0pt
}

\titlespacing*{\section}
{0pt}{1.5ex plus 0.5ex minus 0.5ex}{1ex}

\titlespacing*{\subsection}
{0pt}{1.2ex plus 0.4ex minus 0.4ex}{0.8ex}

\title{Testing ABC Recombination in Semiconductor Materials: A Graphical Approach to Model Assessment and Coefficient Extraction}
\author{%
Barnaby A.I. Lewis,$^{[1]}$ Mengru Sun,$^{[2]}$ Taeheon Kang,$^{[1]}$ Ulrich T. Schwarz,$^{[2]}$\\
Samuel D. Stranks,$^{[1],*}$ Simon Kahmann$^{[1,2],*}$\\[0.8em]
\small $^{[1]}$ Department of Chemical Engineering and Biotechnology, University of Cambridge, Cambridge, UK\\
\small $^{[2]}$ Institute of Physics, Chemnitz University of Technology, Reichenhainer Str. 70, 09126 Chemnitz, Germany\\
\small $^*$ Email: \href{mailto:sds65@cam.ac.uk}{sds65@cam.ac.uk};\\[-0.2em]
\small \href{mailto:simon.kahmann@physik.tu-chemnitz.de}{simon.kahmann@physik.tu-chemnitz.de}
}

\date{\today}

\begin{document}

\maketitle

\begin{bibunit}[unsrt]


\section*{Abstract}

Recombination in photovoltaic absorbers and light emitters is often analysed with the ABC model, combining monomolecular, bimolecular, and Auger--Meitner processes. Yet, coefficients are frequently extracted from optical transients without first establishing whether the model applies, risking physically misleading values. Here, we introduce a graphical approach that tests for conventional ABC kinetics and, when justified, extracts their coefficients. Under conventional ABC conditions, we show that fluence-dependent trajectories must collapse on a characteristic dependence of the rate given by $k_\mathrm{diff}(\Delta n)=A/\Delta n+B+C\Delta n$, which also permits linear extraction of $A$, $B$, and $C$. Considering common cases not following conventional ABC recombination - simulated shallow trapping, measurements on a formamidinium lead iodide thin film, and an InGaN quantum well, we demonstrate how our graphical approach identifies if the ABC model is appropriate or which aspects of recombination are inadequately described. Rather than treating ABC as a default fitting model, our approach makes its validity an experimental question that allows meaningful coefficients to be extracted when it holds and exposes when the model is physically incomplete; thus, demanding the use of alternative models to describe measurements accurately.

\section*{Introduction}

Optical spectroscopy is a powerful tool for extracting information on semiconductor material properties, such as absorption coefficient, bandgap energy, and excited-state lifetimes. Transient techniques, in particular, are often combined with rate-equation modelling to obtain insights into fundamental processes such as radiative recombination, defect-related trapping, or higher-order recombination under strong excitation. This information can then guide the processing optimisation of newly developed materials, for example, through defect passivation, or help to establish whether a material is suitable as an active component in applications, such as an absorber layer in solar cells or a gain medium in lasers.\cite{khanna2005carrier,kirchartz2020photoluminescence}

Time-resolved photoluminescence (TRPL) and transient absorption (TA) spectroscopy are two of the most commonly employed techniques in this context. The PL intensity in the former and the ground-state bleach (GSB) in the latter can be used as measures of the photoexcited carrier population. However, turning these transient signals into recombination rates requires a suitable framework of rate equations (the model) that captures the dominant physical processes.\cite{kirchartz2020photoluminescence,berera2009transient}

\begin{figure}[tb]
    \centering
    \includegraphics[width=0.5\linewidth]{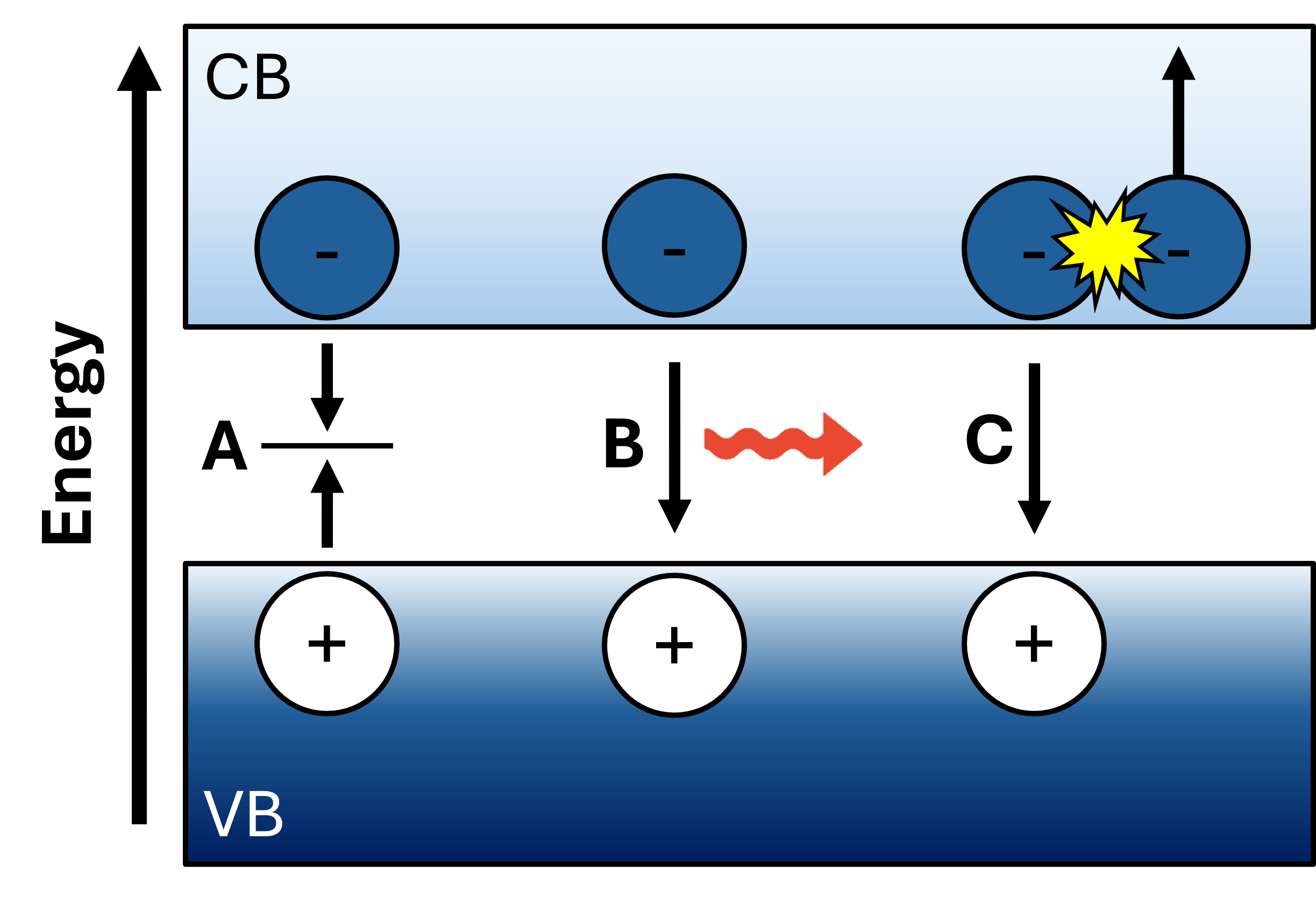}
    \caption{Sketch of the ABC model. Band edge charge carriers can recombine non-radiatively via defects ($A$), through radiative electron--hole recombination ($B$) or non-radiatively via Auger-Meitner processes ($C$).}
    \label{fig:Figure1}
\end{figure}

A commonly used framework, especially in the fields of halide perovskites and InGaN, is the "ABC" model, in which the overall recombination rate is expressed as the sum of three contributions, as illustrated in Figure~\ref{fig:Figure1}: monomolecular recombination ($A$, $\propto \Delta n$), bimolecular radiative recombination ($B$, $\propto \Delta n^2$), and higher-order Auger-Meitner recombination ($C$, $\propto \Delta n^3$), where $\Delta n$ denotes the density of photoexcited charge carriers.\cite{shockley1952statistics,vanroosbroeck1954photon,khanna2005carrier}

Thus, the recombination rate follows:
\begin{equation}
    \frac{\mathrm{d}\Delta n}{\mathrm{d}t} = -A\Delta n -B\Delta n^2 - C\Delta n^3,
    \label{eq:ABCRecombination}
\end{equation}

Throughout this work, we refer to Equation~\ref{eq:ABCRecombination} with carrier-density-independent coefficients $A$, $B$, and $C$ as conventional ABC recombination. In the form considered here, the model necessarily imposes equal densitites of excess electrons and holes, $\Delta n=\Delta p$. When $A$ is associated with trap-mediated recombination, this contribution is treated as an effective first-order loss channel and does not include trap occupancy, individual carrier-capture steps, or detrapping, which are considered in the Shockley-Read-Hall framework.\cite{shockley1952statistics,alkauskas2014first,kiligaridis2021abc}

The ABC model has been used across a wide range of semiconductors.\cite{zhu2021review,david2010differential,wolff_orders_2021,laubsch_origin_2009} A particularly simple consequence is found at low carrier density, where the monomolecular $A$ term dominates and the carrier population decays as a solution of a first order rate equation. This has motivated numerous studies focusing on long-delay TRPL slopes or measurements at low excitation fluence, where the slope is often associated with trap-mediated recombination. It has, therefore, become a common metric for assessing and optimising material quality.\cite{khanna2005carrier,zhu2021review}

Despite this success, ABC remains a simplified description and there are clear cases in which it is insufficient. The effective $A\Delta n$ term, for example, does not describe finite trap occupation and subsequent detrapping of charges back to bands as well as unequal electron and hole concentrations due to photodoping.\cite{feldmann_photodoping_2020} More generally, conventional ABC also assumes that $A$, $B$, and $C$ remain independent of carrier density; changes in carrier localisation, wave function overlap, or carrier redistribution can violate this assumption. This has led to increasingly more complex descriptions of recombination beyond a simple ABC description.\cite{yuan_shallow_2024,chirvony2018trap,kiligaridis2021abc,stranks_journey_2026} Nonetheless, ABC analyses remain widely used, including for transient data that show clear deviations from the assumptions of the model. Before assigning the values of the coefficients, it is therefore important to establish whether the dataset is actually consistent with ABC recombination.

Moreover, even when ABC is appropriate, extracting reliable values of $A$, $B$, and $C$ from transient measurements is not necessarily straightforward. The three contributions dominate over different carrier-density ranges; if the experiment does not sufficiently cover these regimes, one or more rate constants will simply be poorly constrained. In addition, fitting the complete transient is a non-linear problem with potentially strong correlations between $A$, $B$, and $C$. Standard least-squares routines can then depend sensitively on the starting parameters and converge to local minima, apparently producing good fits with unreliable rate constants or no physical meaning.\cite{zhu2021review,zhu2025dynamic,stranks_journey_2026}

Here, we represent transient optical data through the differential recombination coefficient $k_\mathrm{diff}(\Delta n)$ stated as $k_\mathrm{diff}(\Delta n)=A/\Delta n+B+C\Delta n$, so that the three contributions become directly visible over the experimentally accessed carrier-density range. In addition, the expression is linear in $A$, $B$, and $C$ meaning that it permits their extraction without non-linear fitting of the complete transient. We outline the necessary steps for obtaining $k_\mathrm{diff}$ from time-resolved optical measurements, use synthetic data to establish the characteristic signatures of conventional ABC recombination, and show how departures from the underlying assumptions can be identified before rate constants are assigned. Finally, we apply the approach to experimental TRPL data from halide perovskite and InGaN single quantum well thin film samples, illustrating two distinct departures from conventional ABC behaviour.\cite{david2010differential,strak2020instantaneous,rauh2012charge}
Ultimately, our approach helps bridge the gap between recording a transient and understanding the underlying recombination physics, making optical spectroscopy a more reliable and efficient tool for the development of semiconductor materials and devices.

\section*{Analysing ABC carrier recombination -- a graphical approach}

\begin{figure}[tb]
    \centering
    \includegraphics[width=\linewidth]{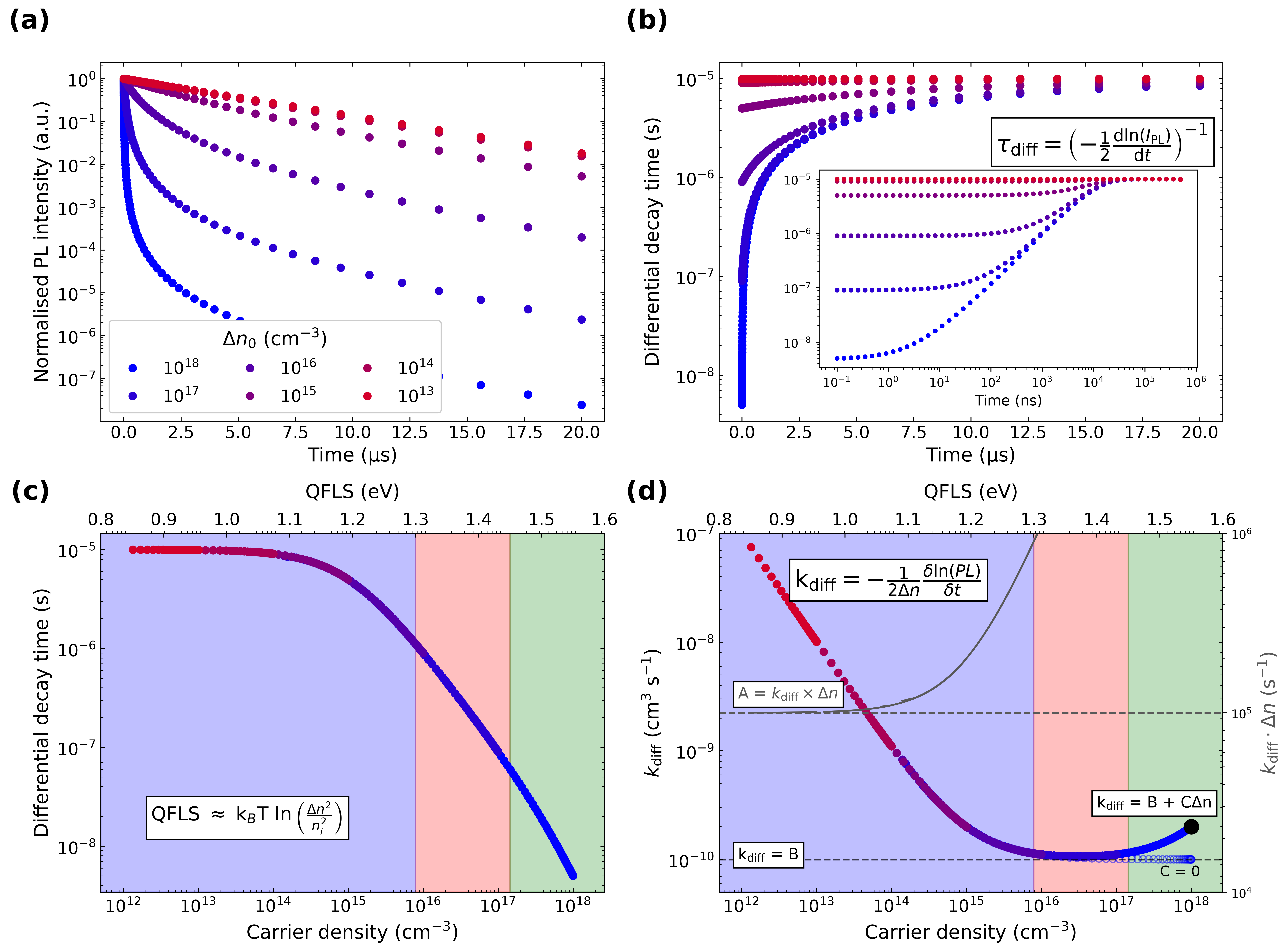}
    \caption{Conventional ABC recombination simulated with $A=10^5~\mathrm{s^{-1}}$, $B=10^{-10}~\mathrm{cm^3\,s^{-1}}$, $C=10^{-28}~\mathrm{cm^6\,s^{-1}}$, and $\Delta n_0=10^{13}$--$10^{18}~\mathrm{cm^{-3}}$. (a) Normalised PL transients. (b,c) Differential lifetime $\tau_\mathrm{diff}$ as a function of time and carrier density, respectively. The inset in (b) extends the time range. (d) Differential recombination coefficient $k_\mathrm{diff}$ (left axis, circles) and $k_\mathrm{diff}\Delta n$ (right axis, grey line). Horizontal dashed lines mark $B$ and $A$, respectively. Upper axes show the illustrative quasi-Fermi level splitting scale calculated at $T=300~\mathrm{K}$ using $n_i=8.05\times10^4~\mathrm{cm^{-3}}$, representative of MAPbI$_3$.}
    \label{fig:Figure2}
\end{figure}

We first illustrate the different recombination regimes using synthetic TRPL data following the ABC model. To generate these transients, we solve Equation~\ref{eq:ABCRecombination} for different initial carrier densities and calculate the corresponding PL intensity assuming equal electron and hole populations and a carrier-density-independent radiative coefficient $B$:

\begin{equation}
I_\mathrm{PL}(t)\propto B\Delta n(t)\Delta p(t)=B\Delta n(t)^2.
\label{eq:PL_density}
\end{equation}

The coefficients used in Figure~\ref{fig:Figure2} are representative in magnitude of those encountered in halide perovskites, but the simulations are not intended to describe a particular material. Figure~\ref{fig:Figure2}(a) shows the normalised PL intensity as a function of time for different initial carrier densities $\Delta n_0$, similar to a fluence-dependent TRPL experiment. Increasing the carrier density leads to a much faster initial decay, as bimolecular and Auger-Meitner recombination become important. However, at long delay times, all traces approach the same exponential decay as the carrier density decreases and the monomolecular $A$ term takes over. Importantly, a measurement starting at sufficiently low carrier density enters this regime almost immediately; thus, it offers little information on the higher-order $B$ and $C$ contributions.

The focus on linear regimes in semi-logarithmic TRPL traces has motivated the use of the differential lifetime, $\tau_\mathrm{diff}$, which describes the instantaneous lifetime of the photoexcited carrier population and has been discussed extensively in the semiconductor literature.\cite{zhu2021review,david2010differential,krueckemeier2021transient} The differential lifetime is obtained directly from the measured PL transient as (see Supplementary Note~\ref{note:signal-order} for derivation, limitations, and handling of transient absorption):

\begin{equation}
\tau_\mathrm{diff} = \left( -\frac{1}{2}\frac{\mathrm{d}\ln(I_\mathrm{PL})}{\mathrm{d}t} \right)^{-1}.
\label{eq:tau_diff_PL}
\end{equation}

As shown for our synthetic data in Figure~\ref{fig:Figure2}(b), $\tau_\mathrm{diff}$ provides a direct visual signature of the changing recombination kinetics. At early times and high carrier density, $\tau_\mathrm{diff}$ is small because bimolecular and Auger-Meitner recombination contribute strongly to the decay. As the carrier population decreases, the traces eventually converge towards a plateau (see also the inset of Figure~\ref{fig:Figure2}(b)). Within the ABC model, this plateau corresponds to the monomolecular lifetime $A^{-1}$.

Since the ABC recombination rate depends only on the momentary carrier density, the individual measurements can also be taken out of the time domain and combined in a plot of $\tau_\mathrm{diff}(\Delta n)$. In other words, two measurements that reach the same carrier density should also exhibit the same differential lifetime, irrespective of their initial excitation density. This 'history-independence' assumes that the sample is not subject to a chemical change or alteration of recombination pathways at common excitation densities due to initial excitation conditions\cite{kiligaridis2021abc,zhu2025dynamic}. This is shown in Figure~\ref{fig:Figure2}(c), where the individual simulated TRPL traces overlap to form one continuous trajectory. At low carrier density, $\tau_\mathrm{diff}$ approaches the constant monomolecular lifetime. With increasing $\Delta n$, the growing contributions of bimolecular and Auger-Meitner recombination progressively shorten the lifetime.\cite{zhu2025dynamic,krueckemeier2021transient}

The representation of $\tau_\mathrm{diff}(\Delta n)$ is already highly informative and has been used, for example, to compare changes in trap-mediated recombination following different material treatments.\cite{krueckemeier2021transient} Here, we take one further step that makes the individual contributions of the ABC model directly accessible by considering the differential recombination coefficient

\begin{equation}
k_\mathrm{diff}(\Delta n) = \frac{1}{\Delta n\tau_\mathrm{diff}}
= -\frac{1}{2\Delta n} \frac{\mathrm{d}\ln(I_\mathrm{PL})}{\mathrm{d}t}.
\label{eq:kdiff_from_PL}
\end{equation}

Using $I_\mathrm{PL}\propto\Delta n^2$, this can equivalently be written as

\begin{equation}
k_\mathrm{diff}(\Delta n) = -\frac{1}{\Delta n^2} \frac{\mathrm{d}\Delta n}{\mathrm{d}t}.
\label{eq:kdiff_density}
\end{equation}

Substitution of the ABC rate equation, Equation~\ref{eq:ABCRecombination}, then gives

\begin{equation}
k_\mathrm{diff}(\Delta n) = \frac{A}{\Delta n}+B+C\Delta n
\label{eq:analytical_kdiff}
\end{equation}

Importantly, Equation~\ref{eq:analytical_kdiff} is linear in the unknown coefficients $A$, $B$, and $C$: for any given carrier density, the factors $1/\Delta n$, $1$, and $\Delta n$ are known. Once the carrier-density scale has been established, the coefficients can therefore be obtained through linear least-squares fitting of $k_\mathrm{diff}(\Delta n)$, without non-linear fitting of the complete TRPL transients.

Figure~\ref{fig:Figure2}(d) shows analysis that makes the  advantage of this transformation particularly clear: the three recombination regimes can be distinguished directly. At low carrier density, highlighted by the lilac background, the $B$ and $C$ contributions are negligible and $k_\mathrm{diff}(\Delta n)\approx\frac{A}{\Delta n}$.

The inverse dependence on carrier density therefore produces the decreasing branch of $k_\mathrm{diff}$. The value of $A$ can be seen particularly clearly by considering the product $k_\mathrm{diff}\Delta n$ (thin grey line), shown on the right axis, for which $k_\mathrm{diff}\Delta n = A+B\Delta n+C\Delta n^2 \longrightarrow A$ at low carrier density. Of course, $A$ can be obtained directly from the low-density plateau of the differential lifetime through $A=1/\tau_\mathrm{diff}$.

The rose region marks the regime in which the contribution $A/\Delta n$ has become small, whereas Auger-Meitner recombination is not yet dominant. Here, $k_\mathrm{diff}$ approaches the constant value $B$, making the bimolecular recombination coefficient directly visible in the transformed data.

Finally, in the green region, the increasing contribution of $C\Delta n$ causes $k_\mathrm{diff}$ to rise with carrier density. The value of $C$ can be extracted particularly clearly by dividing
$k_\mathrm{diff}$ by the carrier density: $\frac{k_\mathrm{diff}}{\Delta n}=\frac{A}{\Delta n^2}+\frac{B}{\Delta n}+C\longrightarrow C$ at high carrier density. Thus, the $+1$ slope of $k_\mathrm{diff}$ identifies the $C$-dominated regime, whereas the limiting value of
$k_\mathrm{diff}/\Delta n$ gives $C$, provided that the absolute carrier-density
scale is known.

Although we introduce the approach here using TRPL, it is not restricted to photoluminescence measurements. The same treatment can be applied to other transient optical probes provided that the relation between the measured signal and carrier density is known. The corresponding treatment for a transient-absorption signal, which is linear in carrier density, is given in Supplementary Note~\ref{note:signal-order}.\cite{berera2009transient}

\section*{Impact of rate variation on the differential recombination coefficient}

\begin{figure}[t!]
    \centering
    \includegraphics[width=0.5\linewidth]{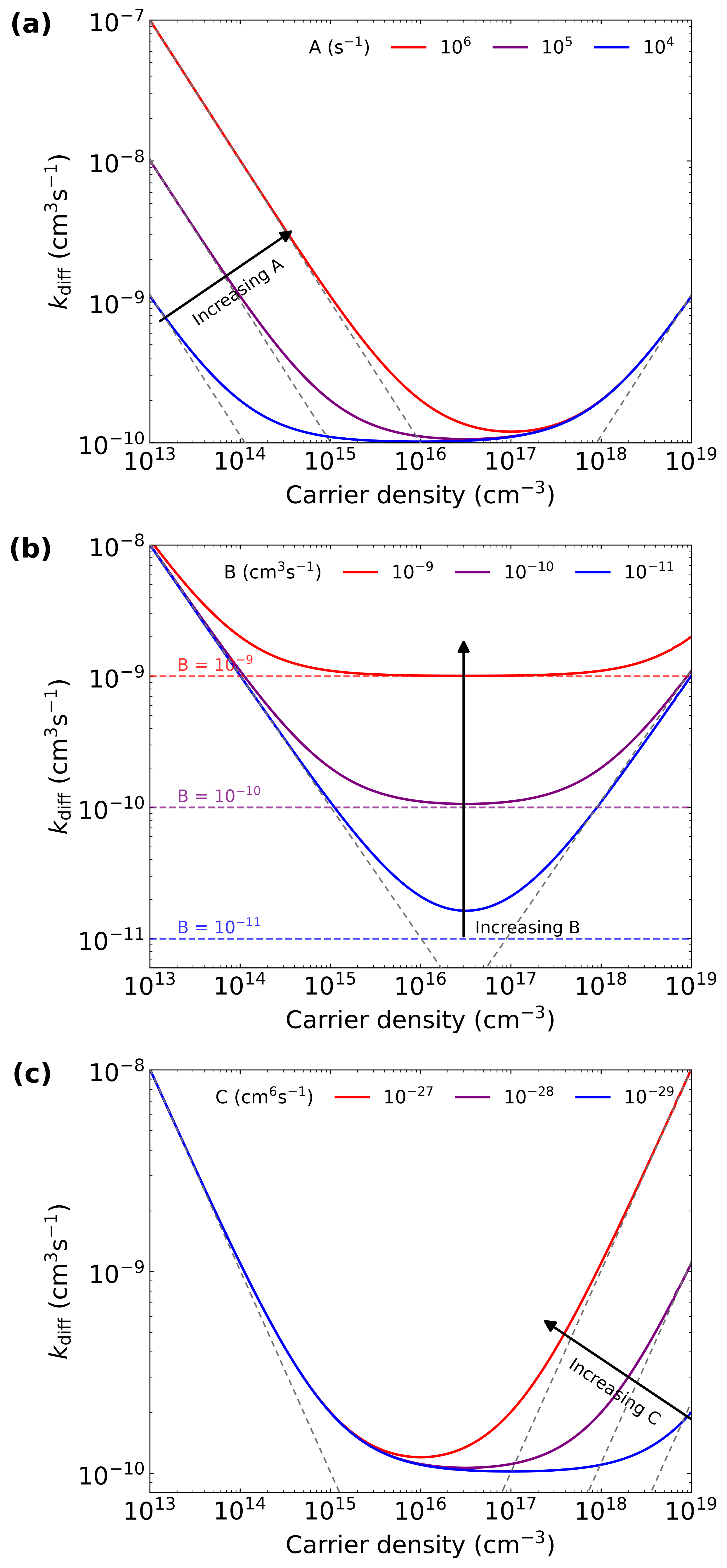}
    \caption{Effect of varying (a) $A=10^4$--$10^6~\mathrm{s^{-1}}$, (b) $B=10^{-11}$--$10^{-9}~\mathrm{cm^3\,s^{-1}}$, and (c) $C=10^{-29}$--$10^{-27}~\mathrm{cm^6\,s^{-1}}$ on $k_\mathrm{diff}(\Delta n)$. Simulations use $\Delta n_0=10^{18}~\mathrm{cm^{-3}}$ and the remaining parameters from Figure~\ref{fig:Figure2}. Arrows indicate increasing coefficient values and dashed lines indicate slope of $-1$ and $+1$, respectively.}
    \label{fig:Figure3}
\end{figure}

Having established how $k_\mathrm{diff}(\Delta n)$ can be used to identify the ABC rate constants, we next illustrate how the shape of the $k_\mathrm{diff}(\Delta n)$ curve changes as the individual rate constants are varied (Figure~\ref{fig:Figure3}). At low carrier density, $k_\mathrm{diff}\approx A/\Delta n$. Consequently, this part of the curve has a slope of $-1$ in the double-logarithmic representation, with its vertical position determined by $A$ (Figure~\ref{fig:Figure3}(a)). Increasing $A$ extends the influence of monomolecular recombination towards higher carrier densities and shifts the transition towards the bimolecular regime.

The coefficient $B$ enters $k_\mathrm{diff}(\Delta n)$ as a carrier-density-independent contribution. Increasing $B$ therefore produces a broader intermediate region in which $k_\mathrm{diff}\approx B$ and the bimolecular rate constant can be read directly from the curve (Figure~\ref{fig:Figure3}(b)). The approximate carrier densities at which the monomolecular and bimolecular contributions, and the bimolecular and Auger-Meitner contributions, respectively, become equal are

\begin{equation}
    \Delta n_{AB}=\frac{A}{B}
    \qquad \mathrm{and} \qquad \Delta n_{BC}=\frac{B}{C}.
\end{equation}

A clearly developed bimolecular plateau requires a sufficiently broad interval between these two carrier densities, corresponding to $B^2\gg AC$. If this condition is not fulfilled, the $A/\Delta n$ and $C\Delta n$ contributions overlap and there is no extended region from which $B$ can simply be read off. The consequence, as apparent from equation~\ref{eq:B-level}, is that for sharp minima, $k_\mathrm{diff,min}$ must be interpreted as an upper bound for $B$. The position of the minimum in the complete curve can also be obtained directly from Equation~\ref{eq:analytical_kdiff}:

\begin{equation}
    \Delta n_\mathrm{min}=\sqrt{\frac{A}{C}}.
\end{equation}

Hence,

\begin{equation}
    k_\mathrm{diff,min}=B+2\sqrt{AC}.
    \label{eq:B-level}
\end{equation}

At high carrier density, the opposite trend is observed: $k_\mathrm{diff}\approx C\Delta n$ and the curve approaches a slope of $+1$ in the double-logarithmic representation. Increasing $C$ shifts this high-density branch upwards and moves the onset of Auger-Meitner-dominated recombination towards lower carrier densities (Figure~\ref{fig:Figure3}(c)).

\section*{Recognising departures from conventional ABC behaviour}

The $k_\mathrm{diff}$ representation can also reveal when conventional ABC is not applicable. If fluence-dependent transients (e.g. TRPL decays at different pulse energy) do not merge into a continuous trace when converting the coordinate into instantaneous carrier density, the decay is not history-independent and the carrier density alone is insufficient to describe the recombination kinetics.\cite{kiligaridis2021abc,zhu2025dynamic} Importantly, even a common trajectory can be described by conventional ABC only if it follows $k_\mathrm{diff}(\Delta n)=A/\Delta n+B+C\Delta n$.

Our diagnostic admits three distinct outcomes. First, if fluence-dependent trajectories do not collapse when expressed in the instantaneous state coordinate $n$, no single-valued rate law $R(\Delta n)$ is justified to describe the recombination dynamics of each charge species. Second, the trajectories may collapse onto a common curve whilst that curve does not follow the distinctive shape dictated by $A/\Delta n+B+C\Delta n$ in Figure~\ref{fig:Figure2}(d); the kinetics can then be represented by the chosen state coordinate but not by conventional constant-coefficient ABC recombination. Third, if the trajectories collapse, follow the ABC functional form, and predict excluded data, extraction of $A$, $B$, and $C$ is justified over the tested density range.

To illustrate theses cases, we first consider simulated TRPL traces from a recombination model that explicitly includes a shallow trap state (see Supplementary Note~\ref{note:shallow-trapping} for details). Unlike the effective monomolecular $A\Delta n$ term of the ABC model, this treatment keeps track of the trap population itself. In addition to the $B$ and $C$ process from above, electrons can be captured into the trap, thermally released back into the conduction band, or recombine with holes in the valence band. In other words, the same instantaneous free-carrier density can be reached with different trap occupancies and thus different subsequent recombination dynamics.\cite{chirvony2018trap,kiligaridis2021abc}

\begin{figure}[tb]
    \centering
    \includegraphics[width=\linewidth]{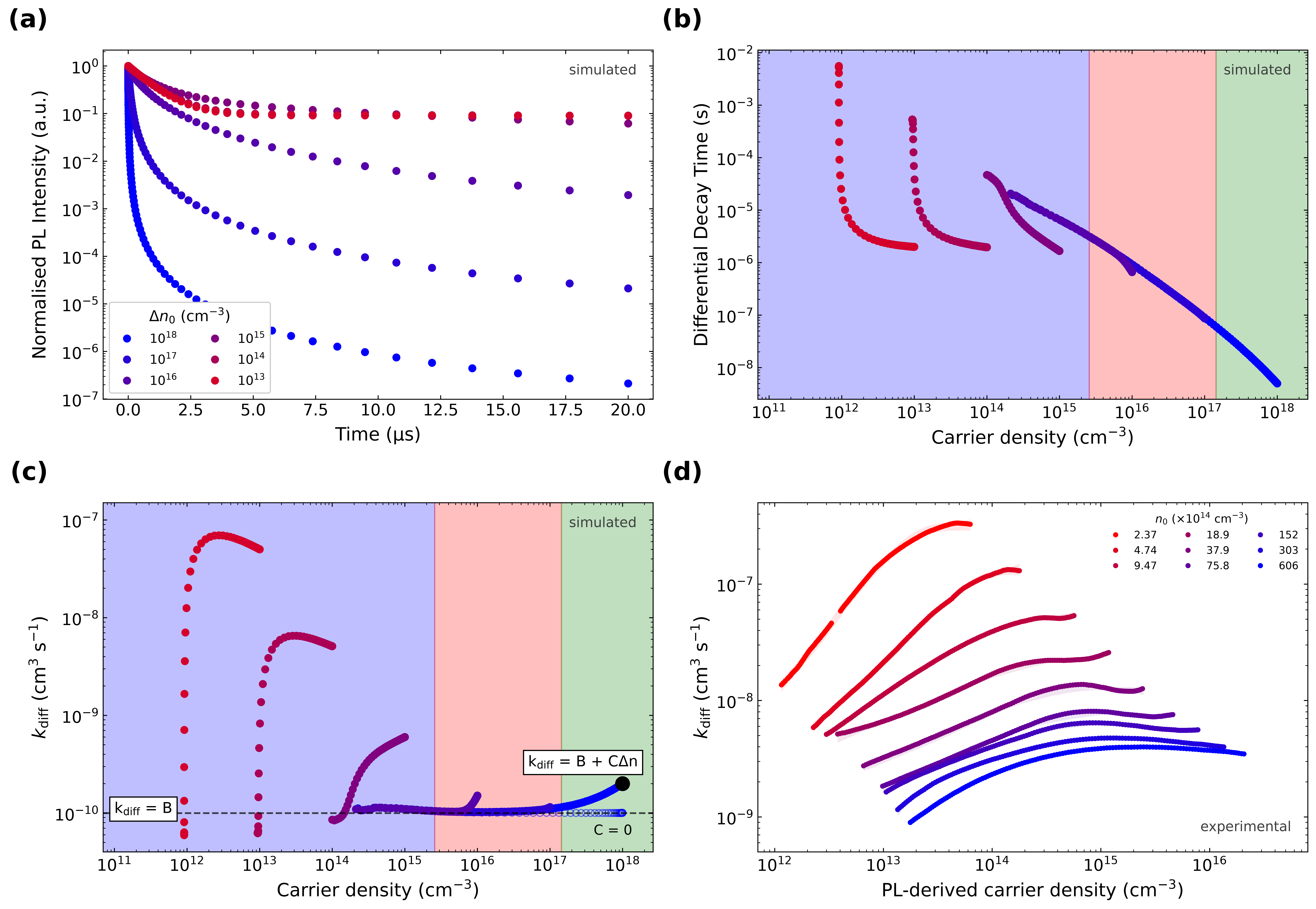}
    \caption{Departures from conventional ABC behaviour. (a) Simulated TRPL data for a model including shallow trapping, detrapping, and recombination of trapped electrons. (b,c) Corresponding differential lifetime $\tau_\mathrm{diff}$ and differential recombination coefficient $k_\mathrm{diff}$, respectively. The horizontal line in (c) marks the simulated bimolecular coefficient. (d) Experimental $k_\mathrm{diff}$ trajectories of a FAPbI$_3$ thin film measured at different initial carrier densities.}
    \label{fig:Figure4}
\end{figure}

The simulated TRPL traces are shown in Figure~\ref{fig:Figure4}(a). At first glance, their overall shape remains similar to the conventional ABC decays considered above. The difference becomes much clearer in the differential representation: the $\tau_\mathrm{diff}$ trajectories obtained at different excitation densities do not form a single continuous curve (Figure~\ref{fig:Figure4}(b)), and the same lack of collapse is apparent in $k_\mathrm{diff}(\Delta n)$ (Figure~\ref{fig:Figure4}(c)). This behaviour originates from the rapid filling of the shallow trap states following photoexcitation. At low initial carrier density, trapping removes a substantial fraction of the free-carrier population and therefore strongly affects the subsequent decay. At higher initial carrier density, only a smaller fraction of the photoexcited population is captured, whereas most carriers recombine through the higher-order channels. Thus, TRPL decays that appear qualitatively similar can nevertheless fail the requirement of history-independent recombination, making the extraction of a single set of ABC coefficients inappropriate.

This failure mode is particularly relevant to halide perovskites, in which shallow trapping and subsequent detrapping can produce delayed luminescence and power-law PL decays rather than the exponential tail expected from a constant $A$ term.\cite{chirvony2018trap,yuan2024powerlaw}

Figure~\ref{fig:Figure4}(d) shows the same analysis applied to power-dependent TRPL measurements of a FAPbI$_\text{3}$ thin film. The $k_\mathrm{diff}$ trajectories obtained at different initial carrier densities remain clearly separated where their density ranges overlap, rather than collapsing onto a common curve. The kinetics are therefore not determined by the instantaneous carrier density alone. Together with the power-law decay tails and the corresponding evolution of $\tau_\mathrm{diff}$ (Supplementary Figure~\ref{fig:fapi-si}), this means trapping and detrapping require the introduction of state variables (e.g. trap occupation) in addition to $\Delta n$, as considered in the ABC model.

\begin{figure}[tb]
    \centering
    \includegraphics[width=1\linewidth]{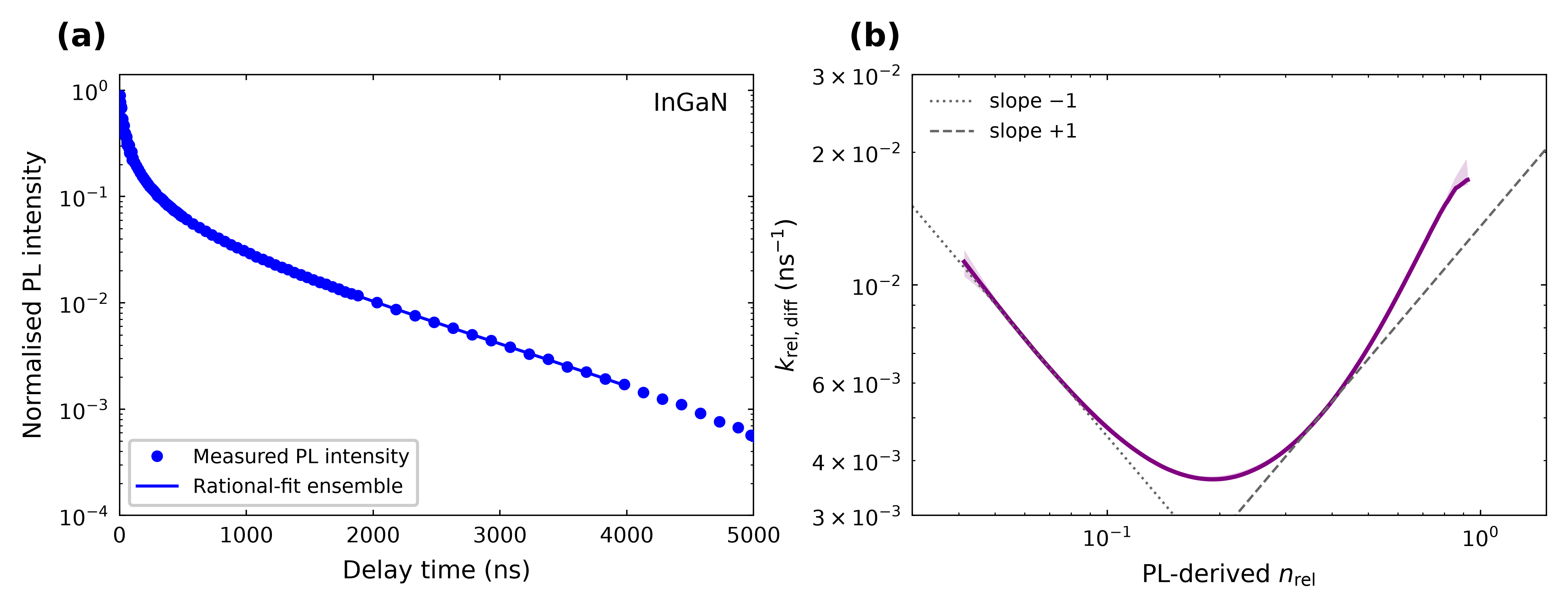}
    \caption{TRPL and differential analysis of the $c$-plane InGaN single quantum well. (a) Normalised high-energy PL intensity; symbols show the measured data and the line and shading the fitting ensemble. (b) Relative differential recombination coefficient as a function of PL-derived $n_\mathrm{rel}$. Grey dotted and dashed lines indicate logarithmic slopes of $-1$ and $+1$, respectively.}
    \label{fig:ingan}
\end{figure}

Figure~\ref{fig:ingan} shows a different departure from conventional ABC behaviour in a $c$-plane InGaN single quantum well (see Figure~\ref{fig:ingan-stitched} for additional data). Figure~\ref{fig:ingan}(a) presents the high-excitation TRPL decay, whereas Figure~\ref{fig:ingan}(b) shows the corresponding relative differential recombination coefficient, $k_\mathrm{rel,diff}$, as a function of the PL-derived relative carrier density (see Supplementary Note~\ref{note:density-scales}). Under the assumptions of conventional ABC recombination, using relative rather than absolute scales does not change the characteristic logarithmic slopes.

At first glance, the transformed data pass through decreasing, nearly flat, and increasing regions and therefore resemble the U/V-shaped response expected when the $A$, $B$, and $C$ contributions dominate successively. Upon closer inspection, however, the high-density branch rises more steeply than the slope of $+1$ required by $k_\mathrm{diff}\propto\Delta n$ for a constant $C$. Equivalently, the local recombination order $\nu$ robustly exceeds three over the same range (Supplementary Figure~\ref{fig:ingan-order}). Thus, although the transient superficially resembles passage through the three ABC regimes, it cannot be described by a constant set of $A$, $B$, and $C$ coefficients.

Such behaviour is plausible for polar InGaN quantum wells, where screening of the internal electric field and redistribution of the carrier population can change the electron-hole wavefunction overlap as the carrier density increases.\cite{david2010polarization,david2017beyond} This can render recombination coefficients carrier-density dependent.\cite{hader_importance_2008,kioupakis_temperature_2013} The present analysis does not distinguish between these possibilities, but our approach clearly presents a deviation from conventional ABC kinetics for the carrier dynamics in the InGaN quantum well.

\section*{Discussion and practical considerations}

As presented, the $k_\mathrm{diff}$ representation can be used both to extract ABC coefficients where conventional ABC is valid and to reveal when such an extraction is not justified. For TRPL, its application first requires the measured PL intensity to provide a reliable measure of carrier density. In particular, $I_\mathrm{PL}\propto\Delta n^2$ assumes equal electron and hole populations and a carrier-density-independent $B$. This relation may fail under low-injection conditions in doped samples, when trapping produces unequal free-carrier populations, or when $B$ itself changes with carrier density.\cite{salis2019imbalance,david2010polarization,kiligaridis2021abc}

The validity of the conventional ABC model must be considered separately. Trapping and detrapping, sample changes, or other additional state variables can make the recombination dynamics depend on more than the instantaneous carrier density, so that measurements at different excitation densities no longer follow a common trajectory. By contrast, carrier-density-dependent recombination coefficients may still produce a common trajectory whilst violating $k_\mathrm{diff}=A/\Delta n+B+C\Delta n$. Both aspects should therefore be checked before constant $A$, $B$, and $C$ values are assigned.\cite{kiligaridis2021abc,david2010polarization}

The experimental requirements depend on the question being addressed. A single transient can be sufficient to construct $k_\mathrm{diff}$ and examine whether its carrier-density dependence is consistent with conventional ABC recombination. With a calibrated carrier-density scale and sufficient coverage of the relevant recombination regimes, the coefficients can also be extracted. However, testing whether the kinetics are history-independent requires several measurements at different excitation fluences with overlapping carrier-density ranges to test for carrier occupation effects (or at the same fluence to test for history independence in the sense of sample stability). In case of the former, a large dynamic range is therefore advantageous, but only insofar as it provides access to the different recombination regimes with sufficient temporal resolution and signal-to-noise ratio. Coefficients associated with regimes that are not experimentally resolved remain poorly constrained.

An important consequence of this analysis is that a departure from conventional ABC recombination is not a dead end. Instead, the nature of the departure can guide the choice of a more appropriate physical description. If fluence-dependent trajectories do not collapse, the first step is to examine whether the measured optical signal still provides a reliable measure of carrier density. If this is established, additional state variables, such as the occupation of trap states, may need to be considered explicitly. Models that track free-electron, free-hole, and trapped-carrier populations, including trapping and detrapping, provide a natural starting point.\cite{kiligaridis2021abc,yuan_shallow_2024}

This is particularly relevant for halide perovskites, where shallow trapping, photodoping, and other processes have repeatedly been shown to produce recombination dynamics beyond the conventional ABC description.\cite{kiligaridis2021abc,yuan_shallow_2024,stranks_journey_2026} By contrast, if the trajectories collapse but do not follow the characteristic ABC dependence, carrier-density-dependent recombination coefficients or other recombination pathways should be considered. The transformation cannot uniquely identify these mechanisms, but it can help narrow down which assumptions need to be revisited. Complementary measurements, such as transient absorption or photoluminescence quantum yield, can then be used to constrain alternative models and establish a more complete picture of the underlying recombination physics.

Finally, quantitative extraction of $B$ and $C$ requires a reliable absolute carrier-density calibration. Non-uniform excitation, carrier transport, surface or interface recombination, and photon recycling can complicate this conversion or make a single carrier density insufficient to describe the measured PL.\cite{piprek_uncertainty_2015} In particular, the coefficient obtained from an externally measured TRPL decay is not the intrinsic radiative coefficient \(B_\mathrm{int}\), but the effective bimolecular coefficient governing the observed net carrier loss.\cite{richter_enhancing_2016,kirchartz2020photoluminescence,crothers_photon_2017} When bimolecular recombination is entirely radiative, this corresponds to the external coefficient \(B_\mathrm{ext}\); photon recycling can make it smaller than \(B_\mathrm{int}\). If additional non-radiative bimolecular loss is present,\cite{bowman_extracting_2022,guo_modulating_2026} the extracted coefficient contains both contributions and should instead be regarded as \(B_\mathrm{eff}\). A constant photon-outcoupling and collection factor cancels upon normalisation, whereas a carrier-density- or time-dependent factor alters the inferred carrier-density coordinate and differential quantities. Recovering \(B_\mathrm{int}\) therefore requires that photon recycling and outcoupling be explicitly considered, generally together with independent carrier-density information.

Moreover, calculating $\tau_\mathrm{diff}$ and $k_\mathrm{diff}$ requires numerical differentiation and therefore amplifies experimental noise. In practice, the accessible range is limited by the temporal resolution at early times and the signal-to-noise ratio towards the end of the transient.\cite{kirchartz2020photoluminescence,krueckemeier2021transient,zhu2021review}

\section*{Conclusion}

We have introduced a simple way of testing for and reading conventional ABC recombination from time-resolved optical measurements. The key step is to represent the transient through $ k_\mathrm{diff}(\Delta n) = \frac{A}{\Delta n}+B+C\Delta n$, which renders the individual contributions of monomolecular, bimolecular, and Auger--Meitner recombination directly visible over the experimentally accessible carrier-density range. Rather than fitting the complete transient decay with three coupled rate constants, the transformation permits the different regimes to be inspected directly and the ABC coefficients to be obtained through linear fitting.

Importantly, the same representation also reveals when such an extraction is not justified. Using a synthetic shallow-trap model as well as experimental halide-perovskite and InGaN single quantum well luminescence, we highlight the breakdown of the ABC model for history-dependent systems and carrier-dependent ABC coefficients.

Although introduced here for TRPL, the same idea can be transferred to other transient optical measurements once the relation between the measured signal and carrier density is known.

\section*{Acknowledgements}

This work was funded by the German Research Foundation (DFG) grant number 542544179. S.K. acknowledges an Early Career Fellowship supported by the Leverhulme Trust (ECF-2022-593) and the Isaac Newton Trust (22.08(i)).
BAIL acknowledges the Cambridge Trust Vice Chancellor’s Fund and the UKRI EPSRC DTP Studentship for funding. BAIL and SDS acknowledge a European Research Council grant (VAPOURISE, 101169608). Views and opinions expressed are, however, those of the authors only and do not necessarily reflect those of the European Union or the European Research Council Executive Agency. Neither the European Union nor the granting authority can be held responsible for them.

\section*{Author contributions}

BAIL: Conceptualisation, Data curation, Investigation, Methodology, Visualisation, Writing – original draft, Writing – review \& editing

MS: Data curation, Investigation, Writing – review \& editing

TK: Resources, Writing – review \& editing

UTS: Formal analysis, Resources, Writing – review \& editing

SDS: Conceptualisation, Funding acquisition, Resources, Supervision, Writing – review \& editing

SK: Conceptualisation, Funding acquisition, Methodology, Resources, Supervision, Visualisation, Writing – original draft, Writing – review \& editing

\clearpage
\putbib[references]
\end{bibunit}

\clearpage
\section*{Supporting Information}

\begin{bibunit}[unsrt]

\setcounter{figure}{0}
\renewcommand{\thefigure}{S\arabic{figure}}
\renewcommand{\theHfigure}{S\arabic{figure}}

\setcounter{equation}{0}
\renewcommand{\theequation}{S\arabic{equation}}
\renewcommand{\theHequation}{S\arabic{equation}}

\setcounter{suppnote}{0}

\subsection*{Experimental details}

\subsubsection*{Halide-perovskite sample and TRPL measurements}

An approximately 190-nm-thick formamidinium lead iodide (FAPI) film was excited at 690~nm. Power-dependent TRPL transients were recorded using a gated iCCD at excitation powers of 2.5, 5, 10, 20, 40, 80, 160, 320, and 640~\textmu W. The excitation spot area was $0.0579~\mathrm{cm^2}$, and the measured absorption at 690~nm was 0.499. The corresponding pulse fluences ranged from 4.32 to $1105~\mathrm{nJ\,cm^{-2}}$, giving estimated initial carrier densities between $2.37\times10^{14}$ and $6.06\times10^{16}~\mathrm{cm^{-3}}$.

The background-subtracted transients were restricted to finite positive intensities at non-negative delay times and normalised to their initial values. Repeated delay-time points were combined using the geometric mean
of the intensities, and the displayed differential quantities were restricted to 10~ns--39.855~\textmu s. The common numerical treatment of the FAPI and InGaN transients is described in Supplementary Note~\ref{note:differentiation}.

\begin{figure}
    \centering
    \includegraphics[width=1\linewidth]{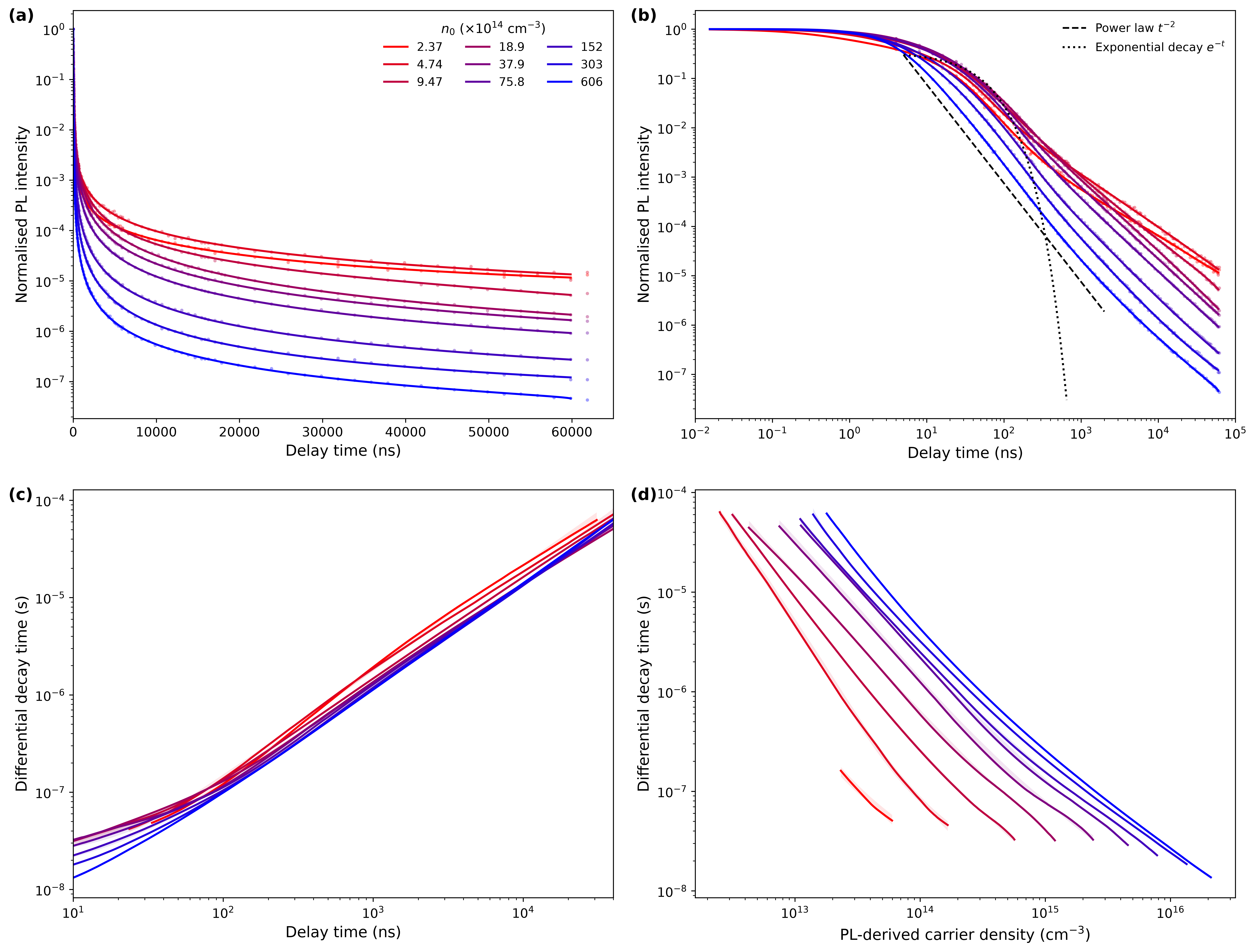}
    \caption{Power-dependent TRPL analysis of a FAPI film. (a,b) Normalised PL intensity as a function of delay time on linear–logarithmic and double-logarithmic axes, respectively. The black lines in (b) are guides to the eye. (c) Differential lifetime as a function of delay time. (d) Differential lifetime as a function of PL-derived carrier density. Lines and shaded areas show the ensemble median and 16th–84th percentile range.}
    \label{fig:fapi-si}
\end{figure}

\subsubsection*{InGaN quantum-well sample and TRPL measurements}

The sample is a $c$-plane InGaN single quantum well. It is excited using a Coherent Discovery DX laser system emitting 800\,nm pulses of 100\,fs duration and 80\,MHz repetition rate. The rate is reduced to 100\,kHz using a pulse picker (PulseSelect, APE) and the photon energy is doubled to 3.1\,eV (400\,nm) using a second harmonic generator (HarmoniXX, APE), leaving the photon energy insufficient to excite the GaN substrate. The beam is directed into an Evident IX 73 inverted microscope equipped with a 2$\times$ macro-objective to create an excitation spot of 45.5\,$\mu$m diameter and an area of 1555.1\,$\mu\text{m}^2$.\\
Using a combination of dichroic mirror and long pass filter, the luminescence is directed towards an Oxford Instrument Kymera 328i spectrometer and detected using an Oxford Instruments iStar gated CCD camera. To enable a higher dynamic range, several measurements of different gate widths and gain were stitched together.

\begin{figure}
    \centering
    \includegraphics[width=1\linewidth]{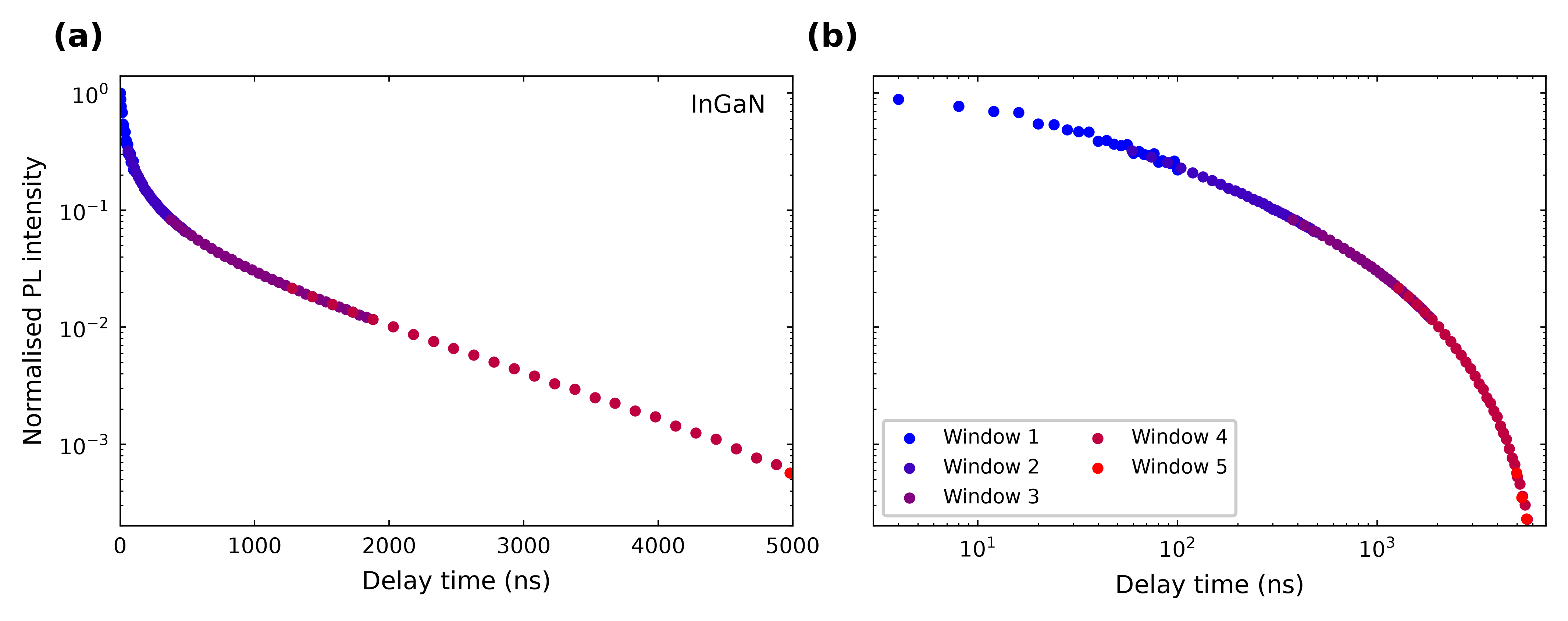}
    \caption{High-energy PL intensity used to construct the 250~\textmu W InGaN decay. The intensity was integrated above $E_\mathrm{split}=2.288~\mathrm{eV}$ and normalised to its value at zero delay. Colours identify the five calibrated and stitch-scaled acquisition windows. The same data are shown against (a) a linear delay-time axis and (b) a logarithmic delay-time axis; the intensity axis is logarithmic in both panels.}
    \label{fig:ingan-stitched}
\end{figure}

\subsubsection*{Processing and differential analysis of the InGaN data}

At long delay times, the spectrally resolved TRPL data show an additional lower-energy emission contribution. To minimise its influence on the differential analysis, the PL intensity was obtained by integrating the spectra above a fixed separation energy of $E_\mathrm{split}=2.288~\mathrm{eV}$. This boundary was held constant throughout the decay to avoid introducing artificial kinetics through a moving spectral window.

The sensitivity to this choice was assessed by repeating the analysis after shifting $E_\mathrm{split}$ by $\pm10$ and $\pm20~\mathrm{meV}$. Over the early-time interval relevant to the high-density behaviour, these changes affected the integrated PL intensity by no more than approximately 1\% and did not alter the conclusion that the local recombination order exceeds three.

The relation between the slope of $k_\mathrm{rel,diff}$ and the local recombination order $\nu$ is given in Supplementary Note~\ref{note:kdiff-order}, whereas the PL-derived relative carrier-density coordinate and the corresponding $k_\mathrm{rel,diff}$ are defined in Supplementary Note~\ref{note:density-scales}. Numerical differentiation and the robustness with respect to the mathematical representation of the decay are discussed in Supplementary Note~\ref{note:differentiation}.

\begin{figure}
    \centering
    \includegraphics[width=0.5\linewidth]{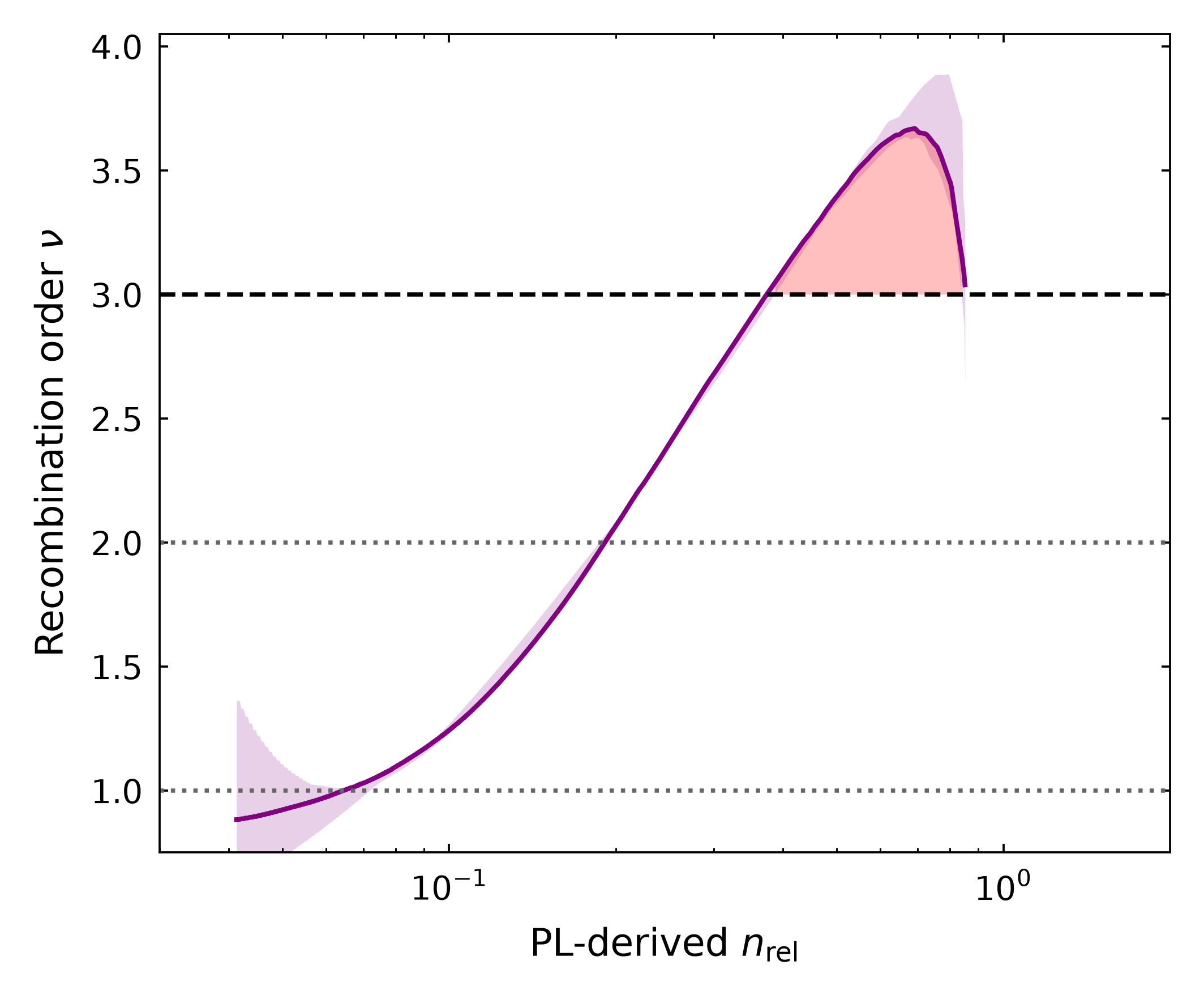}
    \caption{PL-derived local recombination order $\nu$ for the 600~\textmu W InGaN decay as a function of the PL-derived relative carrier density $n_\mathrm{rel}$. The purple curve and band show the ensemble median and 16th--84th percentile range.}
    \label{fig:ingan-order}
\end{figure}

Across the tested spectral boundaries and all retained representations of the measured decay, the high-density branch remained steeper than the $+1$ dependence required for a constant $C$. Equivalently, the PL-derived local recombination order $\nu$ remained above three over the same range (Supplementary Figure~\ref{fig:ingan-order}). The analysis therefore supports rejection of conventional constant-coefficient ABC kinetics.

\clearpage

\suppnotesection{Signal dependence, carrier populations, and the $m$-factor}{note:signal-order}

The treatment introduced in the main text is not restricted to TRPL. What matters is how the measured optical signal depends on the carrier population being followed. If this relationship can be represented over the analysed range as\cite{zhu2021review,strak2020instantaneous}

\begin{equation}
    I(t)\propto\Delta n(t)^m,
\end{equation}

the differential lifetime is

\begin{equation}
    \tau_\mathrm{diff} = \left(-\frac{1}{m} \frac{\mathrm{d}\ln I}{\mathrm{d}t}\right)^{-1},
\end{equation}

and the corresponding differential recombination coefficient becomes

\begin{equation}
    k_\mathrm{diff}(\Delta n) = -\frac{1}{m\Delta n} \frac{\mathrm{d}\ln I}{\mathrm{d}t}.
\end{equation}

In other words, the factor $m$ accounts for how the measured signal scales with the relevant carrier density.

For TRPL, the radiative signal depends on both the free-electron and free-hole populations,\cite{vanroosbroeck1954photon,kirchartz2020photoluminescence}

\begin{equation} I_\mathrm{PL}\propto B\Delta n\Delta p. \end{equation}

Under the conventional ABC assumptions used in the main text, the excess electron and hole populations are equal, $\Delta n=\Delta p$. If $B$ is independent of carrier density, the PL intensity therefore follows $I_\mathrm{PL}\propto\Delta n^2$. This gives $m=2$ and

\begin{equation} k_\mathrm{diff,PL}=-\frac{1}{2\Delta n}\frac{\mathrm{d}\ln I_\mathrm{PL}}{\mathrm{d}t}. \end{equation}

For transient absorption, the relevant signal order depends on the spectral feature being analysed. In the common case of an unsaturated ground-state bleach whose amplitude is linear in the occupation of the relevant electronic states, the signal can be written schematically as\cite{berera2009transient}

\begin{equation} \mathrm{GSB}\propto a_n\Delta n+a_p\Delta p. \end{equation}

Here, $a_n$ and $a_p$ account for different sensitivities to the electron and hole populations. Under the same assumption of equal excess carrier populations, $\Delta n=\Delta p$, the bleach remains proportional to $\Delta n$ and therefore corresponds to $m=1$. For a bleach measured as $\Delta T/T$,

\begin{equation} k_\mathrm{diff,TA}=-\frac{1}{\Delta n}\frac{\mathrm{d}\ln(\Delta T/T)}{\mathrm{d}t}. \end{equation}

The different prefactors used for TRPL and transient absorption therefore reflect how the respective experimental signals scale with carrier density rather than different recombination physics. The same treatment can be applied to other transient observables, provided that the signal--density relationship is known over the analysed range.

Importantly, the use of a single value of $m$ assumes that the relationship between the measured signal and the relevant carrier population remains unchanged throughout the transient. The shallow-trapping model used for Figure~\ref{fig:Figure4} and described in Supplementary Note~\ref{note:shallow-trapping} illustrates why this need not be the case.




Another complication arises when the radiative coefficient itself changes with carrier density. Even if the free-electron and free-hole populations remain equal, the PL intensity then follows\cite{david2010polarization}

\begin{equation} I_\mathrm{PL}\propto B(\Delta n)\Delta n^2. \end{equation}

The corresponding local signal order is

\begin{equation} m_\mathrm{eff}(\Delta n)=\frac{\mathrm{d}\ln I_\mathrm{PL}}{\mathrm{d}\ln\Delta n}=2+\frac{\mathrm{d}\ln B}{\mathrm{d}\ln\Delta n}. \end{equation}

Thus, changes in carrier localisation, redistribution, or electron--hole wavefunction overlap can cause the effective value of $m$ to vary even if $\Delta n=\Delta p$. In this case, the standard $m=2$ transformation is no longer exact.

Taken together, these examples show that a fixed value of $m$ should only be used when the relationship between the measured signal and the relevant carrier population remains approximately unchanged over the analysed range. If this is not the case, the transformed data may still reveal a failure of the underlying assumptions, but the resulting $\tau_\mathrm{diff}$ and $k_\mathrm{diff}$ no longer provide an exact quantitative description of the carrier-density dynamics.

\clearpage

\suppnotesection{Analytical relations for $k_\mathrm{diff}$ and the local recombination order}{note:kdiff-order}

Under the signal--density assumptions discussed in Supplementary Note~\ref{note:signal-order}, the PL intensity scales as $I_\mathrm{PL}\propto\Delta n^2$. Its logarithmic derivative therefore follows the relative change of the carrier population, and Equation~\ref{eq:kdiff_from_PL} can be recast as

\begin{equation} k_\mathrm{diff}(\Delta n)=-\frac{1}{2\Delta n}\frac{\mathrm{d}\ln (I_\mathrm{PL})}{\mathrm{d}t}=-\frac{1}{2\Delta n}\frac{\mathrm{d}\ln(\Delta n^2)}{\mathrm{d}t}=-\frac{1}{\Delta n^2}\frac{\mathrm{d}\Delta n}{\mathrm{d}t}. \end{equation}

In other words, $k_\mathrm{diff}$ is the instantaneous recombination rate divided by the square of the carrier density. For conventional ABC recombination, substitution of Equation~\ref{eq:ABCRecombination} then gives

\begin{equation} k_\mathrm{diff}(\Delta n)=\frac{A}{\Delta n}+B+C\Delta n. \end{equation}

This reproduces Equation~\ref{eq:analytical_kdiff} in the main text.

The same carrier-density dependence can be viewed from a second angle through the local recombination order $\nu$. Rather than assigning one integer order to the complete transient, $\nu$ describes how strongly the instantaneous recombination rate changes at a particular carrier density. Defining $R(\Delta n)=-\mathrm{d}\Delta n/\mathrm{d}t$ and using $R(\Delta n)=k_\mathrm{diff}(\Delta n)\Delta n^2$ gives\cite{rauh2012charge,strak2020instantaneous}

\begin{equation} \nu(\Delta n)=\frac{\mathrm{d}\ln R}{\mathrm{d}\ln\Delta n}=2+\frac{\mathrm{d}\ln k_\mathrm{diff}}{\mathrm{d}\ln\Delta n}. \label{eq:nu_kdiff} \end{equation}

The second form links $\nu$ directly to the local slope of the $k_\mathrm{diff}(\Delta n)$ curve. For conventional ABC recombination, it can be written explicitly as

\begin{equation} \nu(\Delta n)=\frac{A/\Delta n+2B+3C\Delta n}{A/\Delta n+B+C\Delta n}. \label{eq:nu_ABC} \end{equation}

As expected, $\nu$ approaches 1, 2, and 3 in the monomolecular-, bimolecular-, and Auger--Meitner-dominated limits, respectively. A local logarithmic slope $s$ in the $k_\mathrm{diff}(\Delta n)$ representation corresponds to $\nu=s+2$. Thus, a slope exceeding $+1$ and a recombination order exceeding three are two equivalent representations of the same departure from conventional ABC behaviour. Throughout this work, $\nu$ denotes the local recombination order, whereas $m$ denotes the signal order introduced in Supplementary Note~\ref{note:signal-order}.

\clearpage

\suppnotesection{Absolute and relative carrier-density scales and quasi-Fermi-level splitting}{note:density-scales}

\subsubsection*{Absolute carrier-density calibration}

Quantitative extraction of $B$ and $C$ requires an absolute carrier-density scale. For a pulsed experiment, the incident photon fluence per pulse, $\Phi_\mathrm{ph}$, can be obtained from the average excitation power $P$, repetition rate $f_\mathrm{rep}$, photon energy $E_\mathrm{ph}$, and excitation area $A_\mathrm{spot}$:

\begin{equation} \Phi_\mathrm{ph}=\frac{P}{f_\mathrm{rep}E_\mathrm{ph}A_\mathrm{spot}}, \end{equation}

where $E_\mathrm{ph}=hc/\lambda_\mathrm{exc}$. The depth-averaged initial excess carrier density $\Delta n_0$ is then estimated from the number of photons absorbed within the active volume. For a simple layer of thickness $d$,

\begin{equation} \Delta n_0=\frac{\Phi_\mathrm{ph}\eta_\mathrm{abs}}{d}. \end{equation}

Here, $\eta_\mathrm{abs}$ is the fraction of incident photons absorbed in the active layer. Wherever possible, it should be obtained directly from an absorptance measurement. If only an absorbance spectrum is available and reflection and scattering are negligible, it may be estimated as

\begin{equation} \eta_\mathrm{abs}=1-10^{-\mathcal{A}(\lambda_\mathrm{exc})}, \end{equation}

where $\mathcal{A}$ is the measured absorbance at the excitation wavelength. Equivalently, the absorption coefficient can be obtained from $\alpha=\ln(10)\mathcal{A}/d$ and used to calculate $\eta_\mathrm{abs}=1-\exp(-\alpha d)$. If reflection is appreciable, the absorbed fraction should instead be determined from

\begin{equation} \eta_\mathrm{abs}=1-R-T. \end{equation}

This treatment assumes that each absorbed photon initially generates one electron-hole pair and that the resulting carrier population can be represented by a single density.

\subsubsection*{Relative carrier-density representation}

Under the assumptions discussed in Supplementary Note~\ref{note:signal-order}, the PL intensity follows $I_\mathrm{PL}=c\Delta n^2$, where $c$ contains the radiative coefficient and the experimental collection factors. If the initial carrier density $\Delta n_0$ is known, the complete carrier-density trajectory can therefore be reconstructed from the normalised PL transient:

\begin{equation} \Delta n(t)=\Delta n_0\sqrt{\frac{I_\mathrm{PL}(t)}{I_\mathrm{PL}(0)}}. \label{eq:n_from_PL} \end{equation}

Importantly, this procedure does not require an absolute calibration of the detected PL intensity, because the unknown proportionality factor cancels in the intensity ratio. Even when $\Delta n_0$ is not known, the same relationship defines a dimensionless relative carrier density, as used in Figures~\ref{fig:Figure4}(d) and \ref{fig:ingan} of the main text

\begin{equation} n_\mathrm{rel}(t)\equiv\frac{\Delta n(t)}{\Delta n_0}=\sqrt{\frac{I_\mathrm{PL}(t)}{I_\mathrm{PL}(0)}}. \label{eq:n_rel_from_PL} \end{equation}

A corresponding relative differential recombination coefficient can then be introduced as

\begin{equation} k_\mathrm{rel,diff}(n_\mathrm{rel})\equiv\frac{1}{n_\mathrm{rel}\tau_\mathrm{diff}}=\Delta n_0k_\mathrm{diff}(\Delta n). \label{eq:k_rel_diff} \end{equation}

Since $n_\mathrm{rel}$ is dimensionless, $k_\mathrm{rel,diff}$ has units of inverse time rather than $\mathrm{cm^3\,s^{-1}}$. For conventional ABC recombination, the relative representation follows

\begin{equation} k_\mathrm{rel,diff}(n_\mathrm{rel})=\frac{A}{n_\mathrm{rel}}+B\Delta n_0+C\Delta n_0^2n_\mathrm{rel}. \label{eq:k_rel_ABC} \end{equation}

The unknown absolute carrier-density scale therefore changes the magnitudes associated with the $B$ and $C$ contributions, but not the characteristic logarithmic slopes of $-1$, 0, and $+1$. The relative representation can consequently be used to test whether the functional form of conventional ABC recombination is obeyed, even when absolute values of $B$ and $C$ cannot be extracted. The coefficient $A$ remains accessible from the low-density differential lifetime or, equivalently, from the limiting behaviour $n_\mathrm{rel}k_\mathrm{rel,diff}\rightarrow A$.

These relationships still rely on the assumed quadratic dependence of PL intensity on carrier density. If the free-electron and free-hole populations become unequal or $B$ varies with carrier density, $n_\mathrm{rel}$ should be regarded as a PL-derived relative coordinate rather than an exact measure of the carrier population.

\subsubsection*{Quasi-Fermi-level splitting}

When a semiconductor is photoexcited, its electron and hole populations are driven out of equilibrium and can no longer be described by a single Fermi level. Instead, separate quasi-Fermi levels $E_{Fn}$ and $E_{Fp}$ can be assigned to the two populations. Their energetic separation, $\Delta E_F=E_{Fn}-E_{Fp}$, is the quasi-Fermi-level splitting (QFLS) and provides an energetic measure of the degree of excitation.\cite{kirchartz2020photoluminescence,krueckemeier2021transient}

Under non-degenerate, quasi-equilibrium conditions, the QFLS is related to the electron and hole concentrations by

\begin{equation} \Delta E_F=k_\mathrm{B}T\ln\left(\frac{np}{n_i^2}\right), \label{eq:QFLS_general} \end{equation}

where $n$ and $p$ are the total electron and hole concentrations and $n_i$ is the intrinsic carrier concentration. Under the high-injection conditions considered for conventional ABC recombination, the photoexcited populations dominate the equilibrium carrier concentrations and $n\approx p\approx\Delta n$. Equation~\ref{eq:QFLS_general} then reduces to

\begin{equation} \Delta E_F\approx2k_\mathrm{B}T\ln\left(\frac{\Delta n}{n_i}\right). \label{eq:QFLS_from_n} \end{equation}

The QFLS therefore provides an alternative energetic scale for the carrier density. At 300~K, an increase in $\Delta n$ by one order of magnitude raises the QFLS by $2k_\mathrm{B}T\ln(10)\approx0.119~\mathrm{eV}$. For the secondary QFLS axes in Figure~\ref{fig:Figure2}, we assume $T=300~\mathrm{K}$ and $n_i=8.05\times10^4~\mathrm{cm^{-3}}$, corresponding to a representative value reported for MAPbI$_3$.\cite{krueckemeier2021transient} The QFLS axis is included to provide a familiar energetic scale for the synthetic carrier densities and should not be interpreted as describing a specific experimental sample.

Within this carrier-density-based construction, determining the absolute QFLS requires both an absolute carrier-density scale and knowledge of $n_i$. Relative changes in QFLS can, however, be obtained directly from the PL transient. Provided that the radiative coefficient and the optical collection factors remain unchanged, $I_\mathrm{PL}\propto np$ and Equation~\ref{eq:QFLS_general} gives\cite{kirchartz2020photoluminescence}

\begin{equation} \Delta E_F(t)-\Delta E_F(0)=k_\mathrm{B}T\ln\left[\frac{n(t)p(t)}{n(0)p(0)}\right]=k_\mathrm{B}T\ln\left[\frac{I_\mathrm{PL}(t)}{I_\mathrm{PL}(0)}\right]. \label{eq:QFLS_relative} \end{equation}

Under the additional high-injection assumption $n\approx p\approx\Delta n$, the same change can be written as $\Delta E_F(t)-\Delta E_F(0)=2k_\mathrm{B}T\ln[n_\mathrm{rel}(t)]$. Thus, an unknown but time-independent multiplicative factor in the measured PL intensity changes the absolute QFLS by a constant offset, but does not affect its evolution during the transient.

\clearpage

\suppnotesection{Shallow-trapping model}{note:shallow-trapping}

The simulations in Figure~\ref{fig:Figure4}(a)--(c) use a minimal shallow-trapping model in which trap occupation is treated explicitly rather than represented by an effective first-order $A$ term. We consider an intrinsic semiconductor containing one type of electron trap. Free electrons can be captured into unoccupied trap states, thermally released back into the conduction band, or recombine from the trapped state with free holes. Band-to-band radiative and Auger--Meitner recombination are retained as additional loss pathways.

The state of the system is therefore described by the free-electron density $\Delta n$, the free-hole density $\Delta p$, and the occupied trap density $\Delta n_\mathrm{T}$. The total density of available trap states is denoted by $N_\mathrm{T}$. Unlike conventional ABC recombination, the subsequent evolution is not determined by one free-carrier density alone, because two states with the same $\Delta n$ can have different values of $\Delta n_\mathrm{T}$.

The individual rates are written as

\begin{equation} R_\mathrm{Aug}=\frac{C}{2}\left[\Delta n^2(\Delta p+p_0)+\Delta n(\Delta p+p_0)^2\right], \end{equation}

\begin{equation} R_\mathrm{rad}=B\Delta n(\Delta p+p_0), \end{equation}

\begin{equation} R_\mathrm{cap}=k_\mathrm{cap}\Delta n\left(N_\mathrm{T}-\Delta n_\mathrm{T}\right), \end{equation}

\begin{equation} R_\mathrm{det}=k_\mathrm{det}\Delta n_\mathrm{T}, \end{equation}

and

\begin{equation} R_\mathrm{rec}=k_\mathrm{rec}\Delta n_\mathrm{T}(\Delta p+p_0). \end{equation}

Here, $p_0$ denotes an optional equilibrium hole density, $k_\mathrm{cap}$ is the electron-capture coefficient, $k_\mathrm{det}$ is the detrapping rate constant, and $k_\mathrm{rec}$ describes recombination of a trapped electron with a free hole. The coupled carrier populations then evolve according to

\begin{equation} \frac{\mathrm{d}\Delta n}{\mathrm{d}t}=-R_\mathrm{Aug}-R_\mathrm{rad}-R_\mathrm{cap}+R_\mathrm{det}, \end{equation}

\begin{equation} \frac{\mathrm{d}\Delta n_\mathrm{T}}{\mathrm{d}t}=R_\mathrm{cap}-R_\mathrm{det}-R_\mathrm{rec}, \end{equation}

and

\begin{equation} \frac{\mathrm{d}\Delta p}{\mathrm{d}t}=-R_\mathrm{Aug}-R_\mathrm{rad}-R_\mathrm{rec}. \end{equation}

Electron capture therefore changes the free- and trapped-electron populations without removing a hole, whereas detrapping reverses this transfer. Only radiative recombination, Auger--Meitner recombination, and recombination of a trapped electron with a free hole permanently remove an electron--hole pair. The simulated PL intensity is proportional to the radiative rate,

\begin{equation} I_\mathrm{PL}(t)\propto R_\mathrm{rad}(t)=B\Delta n(t)\left[\Delta p(t)+p_0\right]. \end{equation}

For the simulations shown in Figure~\ref{fig:Figure4}(a)--(c), we used $B=10^{-10}~\mathrm{cm^3\,s^{-1}}$, $C=10^{-28}~\mathrm{cm^6\,s^{-1}}$, $k_\mathrm{cap}=10^{-9}~\mathrm{cm^3\,s^{-1}}$, $k_\mathrm{det}=10^{5}~\mathrm{s^{-1}}$, $k_\mathrm{rec}=10^{-11}~\mathrm{cm^3\,s^{-1}}$, $N_\mathrm{T}=10^{15}~\mathrm{cm^{-3}}$, and $p_0=0$. The initial excess electron and hole densities were equal and varied from $\Delta n_0=10^{13}$ to $10^{18}~\mathrm{cm^{-3}}$. These parameters were chosen to illustrate the transition from trapping-dominated behaviour at low excitation density to predominantly higher-order recombination once the trap population becomes saturated; they are not intended to reproduce a particular material.

The simulated PL transients were analysed using the same $m=2$ transformation as the conventional ABC data in the main text. In the presence of asymmetric trapping, this transformation no longer provides an exact quantitative measure of a single carrier population, but it remains useful as a diagnostic.

\suppnotesection{Numerical differentiation and robustness}{note:differentiation}

The FAPI and InGaN transients were analysed using the same numerical differentiation protocol. Because direct differentiation strongly amplifies point-to-point noise, the logarithm of each transient was instead represented by an integrated positive rational decay-rate function in the transformed coordinate $z=\ln(1+t/4~\mathrm{ns})$. The physical-time rate was recovered analytically using $-\mathrm{d}\ln I_\mathrm{PL}/\mathrm{d}t= (-\mathrm{d}\ln I_\mathrm{PL}/\mathrm{d}z)/(t+4~\mathrm{ns})$. The rational functions served only as smooth mathematical representations of the measured decays and were not assigned kinetic meaning.\cite{zhu2021review,strak2020instantaneous}

For each transient, 30 representations were generated by combining rational-function orders $2/2$ through $6/6$, three terminal fitting times, and two residual-weighting schemes. The terminal times were 40, 50, and 60~\textmu s for FAPI and 4000, 4250, and 4500~ns for InGaN. Fits used a soft-$L_1$ loss with a scale parameter of 0.03 and three optimisation starts. Only smooth, pole-free representations with a positive decay rate were retained; no additional monotonicity constraint was imposed on the differential lifetime. Differential quantities were evaluated separately for every representation and reported as the ensemble median and 16th--84th percentile range. For positive quantities, only ranges with an 84th-to-16th percentile ratio no larger than 1.25 were displayed. For the signed local recombination order, the percentile width was instead required to be no larger than one. These ranges describe sensitivity to the numerical representation rather than formal statistical confidence intervals.

The lack of collapse in the FAPI data and the super-cubic high-density behaviour of the InGaN data persisted across the retained ensembles. For InGaN, the latter also remained after shifting the spectral integration boundary by $\pm10$ and $\pm20~\mathrm{meV}$. The exact position of the minimum in $k_\mathrm{rel,diff}$ was more sensitive to the representation and is therefore not used as a quantitative diagnostic.

\renewcommand{\refname}{Supplementary References}
\putbib[references]
\end{bibunit}

\end{document}